\pdfoutput=1
\documentclass[aps,prd,reprint,superscriptaddress,nofootinbib,floatfix]{revtex4-2}
\usepackage{amsmath,amssymb,graphicx}
\usepackage{enumitem}
\usepackage[colorlinks=true,citecolor=blue,linkcolor=blue,urlcolor=blue]{hyperref}

\newcommand{\Nvac}{\langle N_{\rm vac}\rangle}
\newcommand{\Gamp}{G_{\rm amp}}
\newcommand{\cmm}{\,\mathrm{cm^{-3}}}
\newcommand{\nwcm}{\,\mathrm{nW/cm^2}}
\newcommand{\GL}{\Gamma_0L}
\setlist[itemize]{leftmargin=1.1em,itemsep=1pt,topsep=3pt,parsep=0pt}

\begin{document}

\title{Vacuum fluctuations in two-photon superradiance detectors}
\author{Joseph Bramante}
\email{joseph.bramante@queensu.ca}
\affiliation{Department of Physics, Engineering Physics and Astronomy,
Queen's University, Kingston, Ontario K7L 2S8, Canada}
\affiliation{Arthur B. McDonald Canadian Astroparticle Physics Research
Institute, Queen's University, Kingston, Ontario K7L 2S8, Canada}

\author{Rohan Kulkarni}
\email{rohan.kulkarni@queensu.ca}
\affiliation{Department of Physics, Engineering Physics and Astronomy,
Queen's University, Kingston, Ontario K7L 2S8, Canada}
\affiliation{Arthur B. McDonald Canadian Astroparticle Physics Research
Institute, Queen's University, Kingston, Ontario K7L 2S8, Canada}

\date{\today}

\begin{abstract}
Parahydrogen prepared in a coherent superposition of its two lowest vibrational levels has been proposed for detecting dark photons through a two-photon emission process. Such a detector will also amplify vacuum photon fluctuations alongside signal fields. We study vacuum fluctuation amplification in parahydrogen using $1{+}1$D Maxwell--Bloch simulations, and in particular we compare photon counting and output pulse timing for discriminating signal versus vacuum fluctuations. We find that for regimes where the parahydrogen amplifies input signal fields, there are advantageous photon counting strategies to discriminate against vacuum backgrounds. In particular, in the regime where the parahydrogen amplifies both signal and vacuum fluctuations to the point that an order-one fraction of the sample de-excites (a ``saturated regime''), we find that there is a method to discriminate vacuum fluctuations from signal fields using the timing of output photon pulses.
\end{abstract}
\maketitle

\section{Introduction}
\label{sec:intro}

It has long been appreciated that photon emitters sharing a phase radiate together, at a peak intensity that grows with the square of the number of emitters; this is superradiance~\cite{Dicke,GrossHaroche}. There is also a two-photon version of this kind of emission, that has been called paired superradiance~\cite{Yoshimura,Fukumi,BBS}. Paired superradiance arises in atoms or molecules whose excited level is not allowed to decay to the ground level by emitting a single photon, and so must decay by emitting two. Throughout this work our example system for this will be parahydrogen, for which parity rules out a one-photon decay from the first vibrational level $v=1$ to the ground level $v=0$. Compared with traditional superradiance~\cite{GrossHaroche}, there are two differences. The first is that paired superradiance needs a coherent starting state~\cite{Miyamoto14}, whereas traditional superradiance can also start from a full population inversion. Here every emitter starts in the same superposition of its two levels, and the coherence they share is what drives the emission. The second is that the two photons produced in the transition are emitted back to back, with equal and opposite momenta. These two then move through the sample and can trigger additional in-phase pairs (which trigger even more), resulting in a cascade of in-phase two-photon emission.

Cells prepared this way have been proposed for observing neutrino pair emission by atoms and molecules~\cite{Fukumi,Song16,ZhangZhou16,Boyero16,GePasquini22}, for detecting axion dark matter~\cite{Huang,SasaoY}, and for detecting dark photons in a light-shining-through-wall setup~\cite{BBS}. Experiments have observed the two-photon emission in parahydrogen~\cite{Miyamoto14,Miyamoto15,Miyamoto17} and made first steps in preparing the parahydrogen coherently with counter-propagating pump beams from a single laser~\cite{Hiraki}.

While many studies have focused on how paired superradiance could amplify neutrino, dark photon, axions, and other weakly-coupled fields, it bears emphasizing that the prepared coherent cell also amplifies light, and in searches for neutrino pair emission this light is a background~\cite{Vaquero17}. Since the two photons of a pair leave back to back, a photon traveling one way stimulates the emission of a partner traveling the other way, and the cell acts as a phase-insensitive parametric amplifier~\cite{HarrisJain97}. Such an amplifier is therefore also sensitive to noise in the electromagnetic field created by vacuum fluctuations. On general grounds, we can expect vacuum fluctuation noise to add at least one half photon per mode on top of the input~\cite{Caves,Caves2}. 

But of course, the cell, acting like an amplifier, cannot distinguish between whether the input is from vacuum fluctuations or a real signal, and it will amplify both. The gain of the amplifier is quantified by the gain--length product $\GL$, where $L$ is the cell length. The gain rate $\Gamma_0$ is a function of the coherence and number density. This means that increasing the coherence, number density or the length gives us a higher gain. Depending on the value of this gain--length product, we can distinguish our cell in three different regimes: linear stable (below the threshold $\GL=\pi/2$), linear unstable (exponential gain above threshold) and nonlinear, or saturated, where an order-one fraction of the sample de-excites. The gain--length product does not remain constant, but decays over the coherence time $T_2$. If the light grows by enough e-folds before the gain has decayed, the vacuum fluctuations alone grow into a superradiant pulse that carries away a large part of the stored energy, and the cell is nonlinear~\cite{Bai}. Throughout this paper, we will refer to this as either ``a pulse'' or ``a superradiant pulse.'' Otherwise the cell remains a linear amplifier, i.e.\ its output is proportional to its input. In each of these regimes, a detector built from such a cell has to tell a signal apart from the amplified vacuum. In this work, we ask how weak a signal it can detect, and with what sort of readout measurement its sensitivity is optimized.

\begin{figure*}[t]
\includegraphics[width=\textwidth]{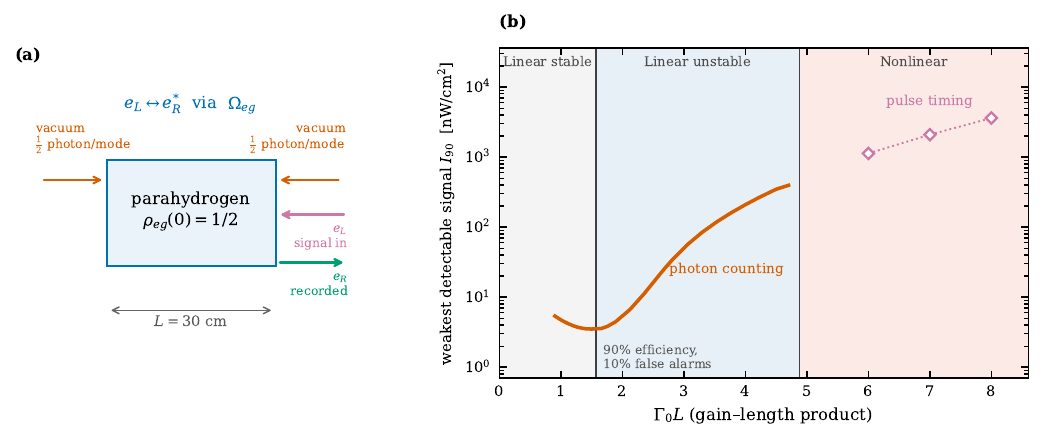}
\caption{\label{fig:map}
    A schematic of the parahydrogen cell and the weakest signal that can be detected against the amplified vacuum. (a)~The cell: a parahydrogen vessel with length $L$, where every molecule is prepared in an equal superposition of $v=0$ and $v=1$, with no inversion ($\rho_{eg}(0)=1/2$). Through the coupling $\Omega_{eg}$, a photon going one way produces a partner going the other way (the left- and right-going fields, $e_L\leftrightarrow e_R^{*}$, in the two-photon emission process), so the vacuum modes in each of the two directions are amplified along with the signal. A weak signal field entering at one face is switched on after the cell is pumped into its excited state, after which photons that this signal creates are recorded. For the parameters used in this study, the cell holds one millimeter-wide transverse mode. (b)~The weakest detectable signal intensity $I_{90}$, the signal strength that passes a cutoff in nine shots out of ten when the vacuum passes it in one shot out of ten (Sec.~\ref{sec:floor}), plotted against $\GL$, the gain--length product, for $L=30\,$cm and $T_2=10\,$ns. The solid orange line shows the limit for photon counting, plotted where the vacuum gives at least about two photons per shot, enough counts for the statistics of Appendix~\ref{sec:stats}. The diamonds show the limit for pulse timing for $\GL \geq 6$, with the cell prepared identically on every shot (Sec.~\ref{sec:timing}). The shading marks the linear stable, linear unstable and nonlinear regimes---the linear unstable regime begins at $\GL=\pi/2$, and in our simulations half the shots emit a pulse at $\GL\approx4.9$, which we take as the onset of saturation. The densities proposed in Refs.~\cite{Fukumi,BBS}, $n=10^{20}$--$2\times10^{21}\cmm$, lie at $\GL\approx13.5$--$270$, i.e.\ deep in this nonlinear regime if $T_2$ stays at $10\,$ns there.
    } \end{figure*}

To do so, we simulate the light and the molecules with the Maxwell--Bloch equations, starting from random vacuum fluctuations, such that each run corresponds to one preparation of the cell. We take the signal to be a weak light field entering one face of the cell, a stand-in for the light that a new-physics process would add, and compare two readout methods for determining whether the light that leaves a cell is from vacuum noise or an external signal field: where the two methods we study will be photon counting and pulse timing. We will find that photon counting works well when the parahydrogen cell is in the linear amplification regime, while when the cell enters the saturated amplification regime, a signal is best detected using pulse timing. Fig.~\ref{fig:map} shows the parahydrogen cell, the three amplification regimes, and the weakest signal that can be detected in each regime.

The remainder of this paper is structured as follows.
In Section~\ref{sec:model}, we lay out the Maxwell--Bloch equations for two-photon transitions in parahydrogen, define the gain--length product $\GL$, and define the experimental protocol we are simulating. In Section~\ref{sec:dark}, we find how fast the light grows in different amplification regimes, and how the coherence of the sample affects the result. In Section~\ref{sec:floor}, we work out the average and the shot-to-shot spread of the amplified vacuum, and from them the weakest signal that photon counting can detect while the cell is linear. In Section~\ref{sec:timing}, we turn to the nonlinear regime, where a signal makes the pulse leave earlier. There we show how the vacuum spreads the delay time of the pulse and how far a signal shifts it, and we find how well timing the pulse detects a signal, also when the preparation varies from shot to shot. We conclude in Section~\ref{sec:summary}. Appendix~\ref{sec:conv} compares our conventions and couplings with earlier work, Appendix~\ref{sec:method} describes the numerical method, and Appendix~\ref{sec:stats} gives the detection statistics behind both readouts. Throughout we use natural units where $\hbar=c=1$.

\section{Maxwell--Bloch model of two-photon transitions in parahydrogen}
\label{sec:model}
In this section, we set up the Maxwell--Bloch model that we use to model the parahydrogen cell. We will find that one number, the gain--length product $\GL$, sets how strongly the cell amplifies. Each shot of the setup in Fig.~\ref{fig:map}(a) proceeds in two stages. First, two counter-propagating pump beams, each with half the ground to excited state energy (where ground and excited are denoted $v=0\to1$), drive the two-photon transition~\cite{Hiraki}. This two-photon excitation transition leaves molecules in an equal superposition of excited and ground state. Since the two pump photons carry equal and opposite momenta, the total momentum imparted to the molecules can be made very small, so that all molecules will have the same phase along the cell. Second, the cell radiates by the reverse process, in which a molecule returns to $v=0$ by emitting two photons back to back, each again at half the $v=0\to1$ energy/frequency. In our simulations, the signal is modeled by a weak field of fixed amplitude, the same in every shot, which enters at one face, again at half the $v=0\to1$ frequency. Since we also will model vacuum fluctuation of the electromagnetic field, either the signal or the vacuum alone can induce the cell to emit photons. 

\subsection{Field equations}
\label{sec:fields}

Following Refs.~\cite{BBS,Bai}, we treat parahydrogen as a two-level system with $|g\rangle=|v{=}0\rangle$ and $|e\rangle=|v{=}1\rangle$, split by the energy $\omega_{eg}$. The right- and left-going light is described by envelopes $E_R$ and $E_L$ at the frequency $\omega=\omega_{eg}/2$, which obey
\begin{equation}
(\partial_t\pm\partial_x)E_{R,L}=-i\left(\Omega_dE_{R,L}+\Omega_{eg}E^{*}_{L,R}\right),
\label{eq:field}
\end{equation}
\begin{equation}
\Omega_d=\frac{\omega n}{2}\left(\alpha_{gg}\rho_{gg}+\alpha_{ee}\rho_{ee}\right),
\qquad
\Omega_{eg}=\frac{\omega n}{2}\,\alpha_{eg}\rho_{eg} .
\label{eq:AB}
\end{equation}
Here $x$ is the position along the cell, $n$ is the number density, and $\rho_{ab}$ are density-matrix elements, while the polarizabilities $\alpha_{gg}$ and $\alpha_{ee}$ belong to the two levels and $\alpha_{eg}$ couples them through the two-photon transition. We list their values in rationalized units in Table~\ref{tab:conv}, and Appendix~\ref{sec:conv} details these conventions, including the value of $\alpha_{eg}$, which has been quoted at a few different values in past references.

In Eq.~(\ref{eq:field}), the term $\Omega_d$ shifts the phase of the light, acting like a refractive index that changes as the molecules de-excite. The term $\Omega_{eg}$ couples each field to the conjugate of the other and is the source of the gain in the two-photon emission system. We solve Eq.~(\ref{eq:field}) together with the two-photon Bloch equations of Ref.~\cite{BBS}, which describe how the light changes the molecules. In our notation they read
\begin{align}
\partial_t\rho_{eg}={}&\frac{i\alpha_{eg}}{4}\left(\rho_{ee}-\rho_{gg}\right)E_RE_L-\frac{\rho_{eg}}{T_2}\nonumber\\
&-\frac{i}{4}\left(\alpha_{ee}-\alpha_{gg}\right)\left(|E_R|^2+|E_L|^2\right)\rho_{eg},\nonumber\\
\partial_t\rho_{ee}={}&-\partial_t\rho_{gg}=-\frac{\alpha_{eg}}{2}\,\mathrm{Im}\left(\rho_{eg}E_R^{*}E_L^{*}\right),
\label{eq:bloch}
\end{align}
starting from $\rho_{eg}=\rho_{ee}=\rho_{gg}=1/2$. The first term drives the coherence through the two-photon transition, and the second is its decay over the coherence time $T_2$. The term in the second line is the AC Stark shift: the light shifts the two levels by different amounts, since their polarizabilities differ, and this turns the phase of the coherence. The last equation returns molecules to $v=0$ as they emit photon pairs, such that the energy of the light and the molecules together is conserved. The constant part of $\Omega_d$ only adds a phase that drops out of these equations, and we leave it out. We keep all nonlinear terms, and we represent the vacuum by a random classical field holding half a photon in every mode (Appendix~\ref{sec:method}). We work in one dimension with one transverse mode and one polarization, take the coherence to be uniform along the cell, and assume a detector that counts every photon leaving the recorded face.

We neglect population relaxation, which happens over a time $T_1$, assuming $T_1\gg T_2$~\cite{Fukumi,BBS,Kuo84,Li01}. We take $T_2=10\,$ns to be our coherence time, the value assumed in Ref.~\cite{BBS}, and in Sec.~\ref{sec:dark} we also look at what changes when $T_2$ is doubled. In the nonlinear regime, we also study the case of $T_2\to\infty$. This is the case when the gain does not decay with time, so that any cell above a certain threshold will eventually de-excite an order-one fraction of the sample in a ``superradiant pulse.''

\subsection{The gain--length product}
\label{sec:axis}

The gain rate $\Gamma_0$ is the magnitude of $\Omega_{eg}$ in the prepared cell. With the light at $\omega=\omega_{eg}/2$ and $\rho_{eg}(0)=1/2$, Eq.~(\ref{eq:AB}) gives us
\begin{equation}
\Gamma_0=\frac{\omega n}{2}\left|\alpha_{eg}\rho_{eg}(0)\right|
=\frac{n\,\omega_{eg}\alpha_{eg}}{8} ,
\label{eq:G0}
\end{equation}
where the $1/8$ comes from three factors of $1/2$: one from the frequency, one from the prefactor of $\Omega_{eg}$ and one from the coherence. This means only the product $n|\rho_{eg}|$ matters for the gain. Hence, throughout this paper we work with the coherent density $2n\rho_{eg}$ and not with $n$. For a perfectly prepared cell the two are the same, and $2n\rho_{eg}$ is what Ref.~\cite{BBS} calls $nr_1$. Earlier papers differ from us in some of these factors and in their units. Their couplings are smaller than ours by factors of $2$ to $16\pi$ (see Appendix~\ref{sec:conv}), where this difference arises from a Heaviside--Lorentz-to-Gaussian conversion error, so the $\GL$ we quote here will correspond to different physical parahydrogen cell parameters in other work. Partly for this reason, we will throughout quote our results in terms of $\GL$ instead of parahydrogen density. Above the threshold
\begin{equation}
\GL=\pi/2 ,
\label{eq:thresh}
\end{equation}
the two counter-propagating fields feed each other faster than light can leak out of the open ends. The cell then turns into what has been called a mirrorless oscillator~\cite{Harris,Ding,Canalias}.

\subsection{Photon number and mode area}
\label{sec:units}

For the purpose of photon counting, we write both the left- and right-going fields in their dimensionless forms $e_{R,L}=E_{R,L}/\sqrt{\omega_{eg}n}$. This means any field $e$ has the intensity $|e|^2\,\omega_{eg}n/2$ listed in Table~\ref{tab:conv}. The photon number leaving the recorded face is then given by
\begin{equation}
N=nS\!\int_0^\infty\!|e_R(L,t)|^2\,dt.
\label{eq:Cph}
\end{equation}
The signal enters as left-going light at the face $x=L$, and we record the right-going light leaving the same face, since that is where the partner of each signal photon will leave. We fix the mode area $S$ by requiring a single diffraction-limited transverse mode, with a Fresnel number $\mathcal{F}\equiv\omega S/2\pi L=1$~\cite{Polder}, where $2\pi/\omega$ is the wavelength of the light, so that the mode is about a millimeter across.

\begin{table}[t]
\caption{\label{tab:conv}Parameters and unit conversions, at $L=30\,$cm and, where a density is needed, $2n\rho_{eg}=10^{21}\cmm$, typical of the proposals of Refs.~\cite{Fukumi,BBS}. Scaled values use $\hat{L}\equiv L/30\,\mathrm{cm}$ and $\hat{n}\equiv2n\rho_{eg}/10^{21}\cmm$. Polarizabilities are $4\pi$ times the Gaussian values of Ref.~\cite{KolosWolniewicz} (Appendix~\ref{sec:conv}).}
\begin{ruledtabular}
\scriptsize
\begin{tabular}{@{}lll@{}}
Quantity & Symbol & Value \\
\hline
Transition energy & $\omega_{eg}$ & $0.5159\,$eV \\
Light frequency & $\omega=\omega_{eg}/2$ & $0.2580\,$eV \\
Two-photon coupling & $\alpha_{eg}$ & $1.38\times10^{-24}\,\mathrm{cm^3}$ \\
Level polarizabilities & $\alpha_{gg},\alpha_{ee}$ &
   $10.1,\,11.0\times10^{-24}\,\mathrm{cm^3}$ \\
Prepared coherence & $\rho_{eg}(0)$ & $1/2$ \\
Coherence time & $T_2$ & $10\,$ns (assumed) \\
Gain rate & $\Gamma_0$ & $n\,\omega_{eg}\alpha_{eg}/8$ \\
Gain--length product & $\GL$ & $135\,\hat{L}\,\hat{n}$ \\
Threshold & $\GL=\pi/2$ & $2n\rho_{eg}$ \\
 & & $=1.16\times10^{19}\cmm$ \\
Intensity unit & $\omega_{eg}n/2$ & $1.24\times10^{12}\,\mathrm{W/cm^2}$ \\
\hline
Fresnel number & $\mathcal{F}=\omega S/2\pi L$ & $1$ (assumed) \\
Wavelength of the light & $2\pi/\omega$ & $4.81\times10^{-4}\,$cm \\
Mode area & $S=2\pi L/\omega$ &
   $1.44\times10^{-2}\,\mathrm{cm^2}$ \\
Cell length & $L$ & $30\,$cm \\
\end{tabular}
\end{ruledtabular}
\end{table}

\section{Regimes of parahydrogen two-photon de-excitation}
\label{sec:dark}

\begin{figure}[t]
\includegraphics[width=\columnwidth]{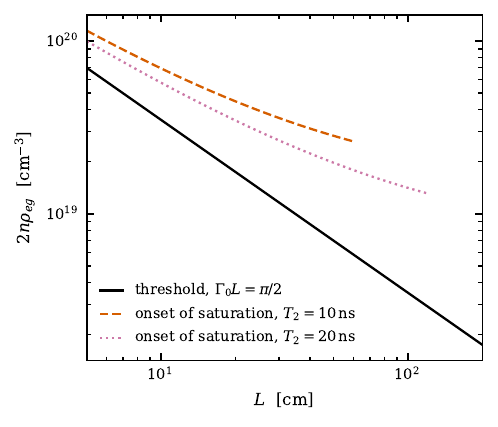}
\caption{\label{fig:plane}
    Regimes of the cell in the plane of its length $L$ and its coherent density $2n\rho_{eg}$ (Sec.~\ref{sec:axis}), which equals $n$ for a perfectly prepared cell. The solid line is the threshold $\GL=\pi/2$, below which the cell is linear stable, and since $\Gamma_0$ grows in proportion to the density, the threshold density falls as $1/L$. The dashed line is the onset of saturation for $T_2=10\,$ns, where the vacuum can just grow into a pulse before the coherence decays (Sec.~\ref{sec:dark})---above it the cell is nonlinear, and between the two lines it is linear unstable. The dotted line shows the same onset for $T_2=20\,$ns, which lies lower because the vacuum has longer to grow. Both onset lines fall more slowly than $1/L$, such that the linear unstable regime widens for longer cells. The onset lines stop where light crosses the cell fewer than five times within $T_2$ (at $L=60$ and $120\,$cm), since beyond that the gain fades too fast for Eq.~(\ref{eq:criterion}) to apply.
    } \end{figure}

In this section, we determine how much gain a cell needs before it stops being linear, which will determine when vacuum fluctuations alone will grow into an observable pulse. We find that for the fiducial parameters assumed in this study, and for a cell length $L=30\,$cm, the onset of saturation lies at $\GL\approx4.9$ for a coherence time $T_2=10\,$ns, and at about $3.6$ when $T_2=20\,$ns. Table~\ref{tab:ops} lists this onset at $T_2=10\,$ns together with the threshold, and Fig.~\ref{fig:plane} maps both against the cell length.

To estimate how fast the light grows, we consider an idealized case where we hold the gain fixed and no light enters the cell from either face. Then Eq.~(\ref{eq:field}) has solutions growing as $e^{\lambda t}$, where the growth rate $\lambda$ of the open cell is given by~\cite{Bai}
\begin{equation}
(qL)\cot(qL)=-\lambda L,\qquad (qL)^{2}=(\GL)^{2}-(\lambda L)^{2},
\label{eq:lambda}
\end{equation}
where $q$ is the wavenumber of the growing solution along the cell. At threshold Eq.~(\ref{eq:lambda}) gives $\lambda=0$, i.e.\ the gain just balances the light leaking out of the open ends, while well above threshold this leakage matters less and less, and $\lambda$ approaches the gain rate $\Gamma_0$.

The gain, however, does not last, since it comes from the coherence, which decays over the time $T_2$. It therefore falls as $\Gamma(t)=\Gamma_0e^{-t/T_2}$, and $\lambda$ falls with it until growth stops when $\Gamma(t)L$ drops back to $\pi/2$, at the time $t_c=T_2\ln(2\GL/\pi)$. In other words, the cell has until $t_c$ to make a pulse---if the light de-excites the molecules appreciably before then, a pulse leaves the cell, and otherwise the cell remains a linear amplifier.

To decide which of these happens, we can compare how much the cell's light grows prior to $t_c$, with how much it has to grow to make a pulse, and define the onset of saturation as the point where the two are equal, 
\begin{equation}
\int_0^{t_c}\lambda\,dt=\frac{1}{2}\ln\frac{N_{\rm sat}}{N_{\rm seed}},
\label{eq:criterion}
\end{equation}
where left side of this expression is the growth in e-folds of the amplitude, with $\lambda$ following Eq.~(\ref{eq:lambda}) with $\Gamma(t)$ in place of $\Gamma_0$. On the right side of the expression $N_{\rm seed}$ is the photon number of the vacuum fluctuation that starts a pulse and $N_{\rm sat}$ that of a saturated pulse, so altogether this quantifies the growth needed to make a pulse. In our simulations the seed is a few photons, while a pulse carries about $10^{18}$ photons, so the growth needed is roughly $20$ e-folds. We use this value for every $L$ and $T_2$. Since this value enters through a logarithm, a tenfold change in either photon number moves the onset of saturation only by a few percent in $\GL$.

We have checked Eq.~(\ref{eq:criterion}) against the simulations, which requires deciding when a simulated shot emits a pulse. The two cases are easy to tell apart in time. In a linear shot, the light keeps growing until $t_c$ and leaves just after, whereas a pulse depletes part of the coherence that gives it gain, and so ends sooner. We therefore say that a shot emits a pulse when half of its light has left the cell before the time $t_c$, and take the simulated onset of saturation to be the density at which half of the shots do so. For both values of $T_2$, the simulated onset at $L=30\,$cm lies within a few percent of where Eq.~(\ref{eq:criterion}) holds.

In summary, a cell with $L=30\,$cm and $T_2=10\,$ns passes through three regimes as its density increases.
\begin{itemize}
\item \textbf{Linear stable}, for $\GL<\pi/2$. The gain cannot make up for the light leaking out of the open ends, so the light does not grow in time, and the cell is a linear amplifier.
\item \textbf{Linear unstable}, for $\pi/2<\GL\lesssim4.9$. The vacuum grows exponentially, but the coherence decays before the light can appreciably de-excite the molecules. The cell therefore remains a linear amplifier.
\item \textbf{Nonlinear}, for $\GL\gtrsim4.9$. The vacuum grows into a pulse before the coherence decays, and a pulse leaves the cell even when no signal is present.
\end{itemize}

Using Eq.~(\ref{eq:criterion}), Fig.~\ref{fig:plane} shows these regimes for other cell lengths and densities. As the cell gets longer the threshold density falls as $1/L$, while the onset of saturation falls more slowly, so the linear unstable regime gets wider. This is because the available growth scales as $T_2/L$, whereas the growth needed only changes logarithmically. We note that Eq.~(\ref{eq:criterion}) assumes the light keeps up with the decaying gain, which requires light to cross the cell many times within $T_2$, and the onset lines in Fig.~\ref{fig:plane} therefore stop where it crosses fewer than five times.

\begin{table}[t] \caption{\label{tab:ops}Detection limits at $L=30\,$cm and $T_2=10\,$ns, grouped by regime. Intensities are those of a signal entering the cell at one face, switched on when the cell is prepared, and spread over the mode area $S$. $I_{\rm min}$: the single-shot detection limit, a signal equal to one standard deviation of the background. $I_{90}$: the signal found with $90\%$ efficiency at a $10\%$ false-alarm rate, by photon counting in the first two blocks and by pulse timing in the third. $M$: the effective number of equal, independent parts of the light (Sec.~\ref{sec:floor}), which falls to one early in the linear unstable regime. The first three counting rows lie in the best counting range of Fig.~\ref{fig:floor}. The onset of saturation is where half the simulated shots emit a pulse (Sec.~\ref{sec:dark}). Each value is the mean over sixteen independent ensembles of $512$ shots, and its error is the standard error of that mean.}
\begin{ruledtabular}
\scriptsize
\begin{tabular}{lccccc}
 & $\GL$ & $2n\rho_{eg}$ & $M$ &
 $I_{\rm min}$ & $I_{90}$ \\
 & & [$10^{19}\cmm$] & & \multicolumn{2}{c}{[$\mathrm{nW/cm^2}$]} \\
\hline
\multicolumn{6}{l}{\textit{Linear stable}}\\
 & $1.25$ & $0.93$ & $4.84\pm0.14$ & $0.867\pm0.007$ & $3.77\pm0.04$ \\
 & $1.50$ & $1.11$ & $3.46\pm0.09$ & $0.806\pm0.008$ & $3.51\pm0.04$ \\
threshold & $\pi/2$ & $1.16$ & --- & --- & --- \\
\multicolumn{6}{l}{\textit{Linear unstable}}\\
 & $1.75$ & $1.30$ & $2.34\pm0.05$ & $0.845\pm0.009$ & $3.82\pm0.05$ \\
 & $2.70$ & $2.00$ & $1.04\pm0.02$ & $5.12\pm0.06$ & $26.6\pm0.4$ \\
 & $4.50$ & $3.34$ & $1.03\pm0.03$ & $66.9\pm1.0$ & $348\pm7$ \\
saturation & $4.88$ & $3.62$ & --- & --- & --- \\
\multicolumn{6}{l}{\textit{Nonlinear; pulse timing}}\\
 & $6.00$ & $4.45$ & --- & --- & $1130\pm20$ \\
 & $7.00$ & $5.19$ & --- & --- & $2090\pm30$ \\
 & $8.00$ & $5.93$ & --- & --- & $3610\pm90$ \\
\end{tabular}
\end{ruledtabular}
\end{table}

\section{Detector sensitivity with vacuum fluctuations}
\label{sec:floor}

In this section, we determine the weakest signal that can be detected by counting photons while the cell remains a linear amplifier. There are two consequences of having the amplified vacuum. First, leaving a cell prepared at some gain without giving it any signal gives us an output in the form of the amplified vacuum. From the output of any signal we must subtract the average of the amplified vacuum, which we can measure over many shots. Second, the amplified vacuum changes from shot to shot. The output from any signal that could be detected from such an amplifier needs to beat the shot-to-shot spread of the amplified vacuum. A signal weaker than the amplified vacuum itself can still stand one standard deviation above it, as long as the spread is smaller than the average.

\begin{figure}[t]
\includegraphics[width=\columnwidth]{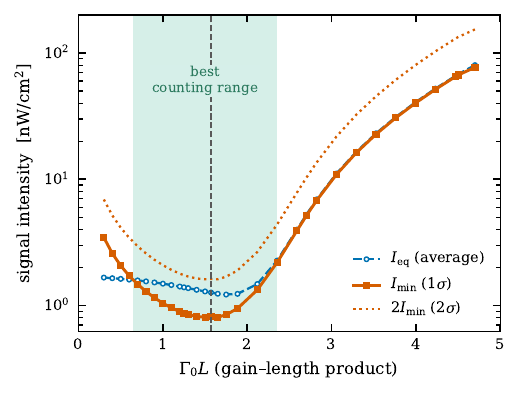}
\caption{\label{fig:floor}
    The average and the shot-to-shot spread of the amplified vacuum against $\GL$, both expressed as signal intensities, at $L=30\,$cm and $T_2=10\,$ns. The circles (blue, dashed) show the vacuum-equivalent intensity $I_{\rm eq}$, i.e.\ the signal that adds as many output photons as the vacuum does on average. The squares (orange, solid) show $I_{\rm min}$, the signal that adds as many photons as one standard deviation of the photon number in a shot with no signal---our single-shot detection limit---and the dotted line shows $2I_{\rm min}$. Near threshold (vertical dashed line) the squares fall below the circles, so a signal weaker than the average vacuum can still be detected at one standard deviation, but the dotted line never falls below them. Above $\GL\approx2.4$ the squares join the circles, since the light there has a single part ($M=1$, Sec.~\ref{sec:floor}) and its spread equals its average. The shaded band marks the best counting range of Sec.~\ref{sec:floor}. Each point is one density, simulated with sixteen independent ensembles of $512$ shots.
    }
\end{figure}

As Fig.~\ref{fig:floor} shows, the ratio of the spread to the average is smallest near threshold. The spread of the photon number in one shot has two sources. At low gain the cell emits less than one photon per shot, and the spread is set by Poisson noise, $\sqrt{\Nvac}$, which then exceeds $\Nvac$ itself. Once the cell emits many photons, $\sqrt{\Nvac}\ll\Nvac$, and what remains is the thermal fluctuation of the light itself. To estimate this fluctuation, consider first the cell below threshold, where new vacuum fluctuations keep entering for as long as it emits. The light in one shot is then a sum of several parts, each grown from vacuum that entered at a different time and each varying independently from shot to shot, and for $M$ equal parts the spread is the average divided by $\sqrt{M}$~\cite{Goodman}. Above threshold, the light grows exponentially in time. This means the part grown from the vacuum present at the start is amplified the longest, and it outgrows the parts that start later. In our simulations this one part holds nearly all the light by $\GL\approx2.4$, where $M$ has fallen to about one and the circles and squares of Fig.~\ref{fig:floor} meet. In other words, the light has the same shape in every shot and only its overall amount changes, with a spread equal to its average. Near threshold the Poisson noise is already small, while the light still has about three parts. Hence, photon counting works best there, and its detection limit changes little across the shaded range of Fig.~\ref{fig:floor}, which we call the best counting range.

In order to compare the vacuum with a signal, we convert photon numbers into signal intensities. We write $N_{\rm sub}$ for the photon number $N$ of Eq.~(\ref{eq:Cph}) after subtracting the vacuum's own zero-point flux. This is the number of photons the cell itself produces in one shot (see Appendix~\ref{sec:method}). For a shot with no signal we call it $N_{\rm vac}$. A signal switched on when the cell is prepared adds photons in proportion to its intensity, and we define the number it adds per unit intensity as
\begin{equation}
\Gamp\equiv\frac{\langle N_{\rm sub}\rangle-\Nvac}{|e_{\rm sig}|^{2}},
\label{eq:Gamp}
\end{equation}
where $\langle N_{\rm sub}\rangle$ and $\Nvac$ are averages over many shots with and without the signal, and $|e_{\rm sig}|^2$ is the signal intensity in the units of Sec.~\ref{sec:units}. Dividing the average and the spread of $N_{\rm vac}$ by $\Gamp$, and multiplying by $\omega_{eg}n/2$ to restore physical units, turns them into signal intensities,
\begin{equation}
\begin{aligned}
I_{\rm eq}&=\frac{\omega_{eg}n}{2}\frac{\Nvac}{\Gamp},\\
I_{\rm min}&=\frac{\omega_{eg}n}{2}
\frac{\sqrt{\mathrm{Var}[N_{\rm vac}]+\tfrac12\Nvac}}{\Gamp}.
\end{aligned}
\label{eq:emin}
\end{equation}
Here $I_{\rm eq}$, which we call the vacuum-equivalent intensity, is the signal that adds as many photons as the vacuum does on average, and likewise $I_{\rm min}$ is the signal that adds as many photons as one standard deviation of $N_{\rm vac}$, which we take as the single-shot detection limit. The term $\tfrac12\Nvac$ in Eq.~(\ref{eq:emin}) restores half of the Poisson noise, which the classical vacuum of our simulation misses (Appendix~\ref{sec:method}), and the ratio of the two intensities is then
\begin{equation}
\frac{I_{\rm min}}{I_{\rm eq}}=\sqrt{\frac{1}{M}+\frac{1}{\Nvac}} .
\label{eq:ratio}
\end{equation}
Its two terms are the two sources of spread described above, the fluctuations of the light and the Poisson noise. The values of $M$ in Table~\ref{tab:ops} follow from this equation, with the other three quantities taken from the simulations.

We see in Fig.~\ref{fig:floor} that below threshold $I_{\rm eq}$, shown by the circles, changes little with the gain, since the gain multiplies the vacuum and the signal alike, and it stays close to
\begin{equation}
I_{\rm eq}\approx\frac{\omega^{2}}{4\pi L^{2}} ,
\label{eq:Ieq}
\end{equation}
which is about $1.4\nwcm$ at $L=30\,$cm, the intensity of one photon per round trip of the cell spread over the mode area $S$. Half of this photon is the vacuum that enters with the signal through the same face and accompanies any signal, while the other half enters through the far face and is the minimum noise that any phase-insensitive amplifier must add~\cite{Caves}. Above threshold $I_{\rm eq}$ rises, since the vacuum is already inside the cell when the growth starts, while the signal first has to enter through the face. The detection limit rises with it, about a hundredfold across the linear unstable regime (Table~\ref{tab:ops}).

We note that one standard deviation is a lenient criterion. In particular, the statement that a signal weaker than the average vacuum can be detected only holds at this level---already at two standard deviations the required signal lies above $I_{\rm eq}$ everywhere (Fig.~\ref{fig:floor}). For Table~\ref{tab:ops} and Fig.~\ref{fig:map}(b) we therefore use a stricter criterion, $I_{90}$, which also puts the two readouts on the same footing: the signal detected with $90\%$ efficiency at a $10\%$ false-alarm rate. With the vacuum alone the photon number passes a fixed cut in one shot out of ten, and with the signal present it has to pass in nine shots out of ten. Since this asks for few misses as well as few false alarms, $I_{90}$ is four to five times larger than $I_{\rm min}$ (Table~\ref{tab:ops}). The same criterion is used for pulse timing, as detailed in Appendix~\ref{sec:stats}.

\begin{figure*}[t]
\includegraphics[width=\textwidth]{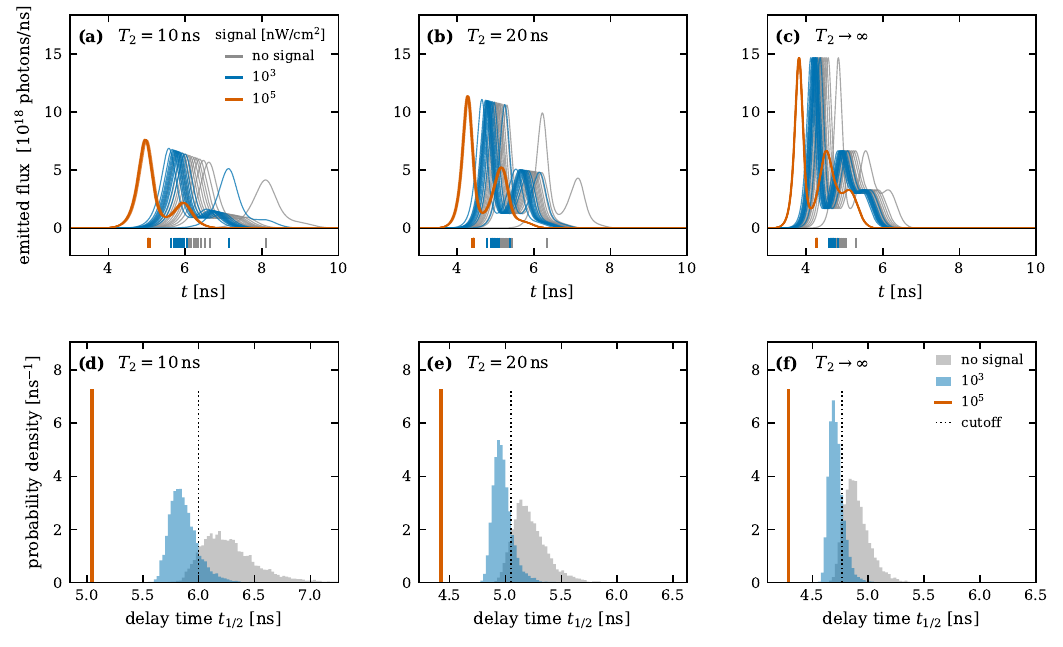}
\caption{\label{fig:response}
    Emitted pulses and their delay times in the nonlinear regime, with and without a signal, at $L=30\,$cm and $\GL=6$---the first nonlinear row of Table~\ref{tab:ops}. Top to bottom, we show the emitted flux of single shots and the distribution of delay times over all shots, with $T_2=10\,$ns, $20\,$ns and $T_2\to\infty$ from left to right. (a)~Emitted flux for $T_2=10\,$ns, for twelve shots at each signal intensity---no signal (gray), $10^3\nwcm$ (blue) and $10^5\nwcm$ (orange). The shots are picked at even intervals through the spread of delay times, and the ticks below the axis mark each shot's delay time $t_{1/2}$, i.e.\ when half of its photons have left. A stronger signal makes the pulses earlier and less scattered, such that at $10^5\nwcm$ the twelve nearly coincide. An earlier pulse also peaks higher, since it finds more of the coherence left. The smaller peak that trails each pulse is the ringing familiar from superfluorescence~\cite{GrossHaroche}, in which the molecules take back part of the light and emit it again. (b)~The same for $T_2=20\,$ns, where the pulses come earlier and peak higher because the coherence lasts longer. (c)~The same for $T_2\to\infty$, where the growth rate stays fixed. Here every pulse has nearly the same height, and a signal only moves it earlier. (d)--(f)~Probability density of the delay time for all $8192$ shots at the $T_2$ of the panel above, in $25\,$ps bins, with no signal (gray) and at $10^3\nwcm$ (blue). At $10^5\nwcm$ the delay times scatter by only about $10\,$ps, less than a bin, so a line (orange) marks their mean. The dotted cutoff is set so that one shot in ten with no signal leaves before it, as in the timing efficiency of Fig.~\ref{fig:burst}(c).
    }
\end{figure*}

\section{Using pulse timing to discriminate signal from vacuum fluctuations}
\label{sec:timing}

In the nonlinear regime the vacuum alone is enough to make the cell give a superradiant pulse, so besides counting the photons we can also time when the pulse leaves. A signal acts as a weak trigger~\cite{Yoshimura} and makes the pulse leave earlier. To be detected with our criterion $I_{90}$, it has to carry a few times as many photons as the vacuum fluctuation that starts the pulse. At $L=30\,$cm this limit is of order a microwatt per square centimeter just above the onset of saturation and rises with density (Table~\ref{tab:ops}). At any realistic $T_2$ the photon number responds to the signal as well, and we compare the two readouts at the end of this section.

Let us first look at what a signal does to the pulse, which we show in Fig.~\ref{fig:response}. We describe each pulse by its delay time $t_{1/2}$, i.e.\ the time at which half of its photons have left the cell.\footnote{At a given $T_2$ the time of the peak differs from $t_{1/2}$ only by a constant, and we use $t_{1/2}$ to have one definition of time throughout the paper.} With no signal, the delay time changes from shot to shot. Once there is a signal the pulses leave earlier and are also less scattered, as can be seen for single shots in panels (a)--(c) and for all shots in panels (d)--(f). The dotted cutoff is placed such that with no signal only one shot in ten leaves before it. At $10^3\nwcm$ eight to nine shots in ten leave before it, and at $10^5\nwcm$ every shot does, with little difference between the three values of $T_2$.

\begin{figure*}[t]
\includegraphics[width=\textwidth]{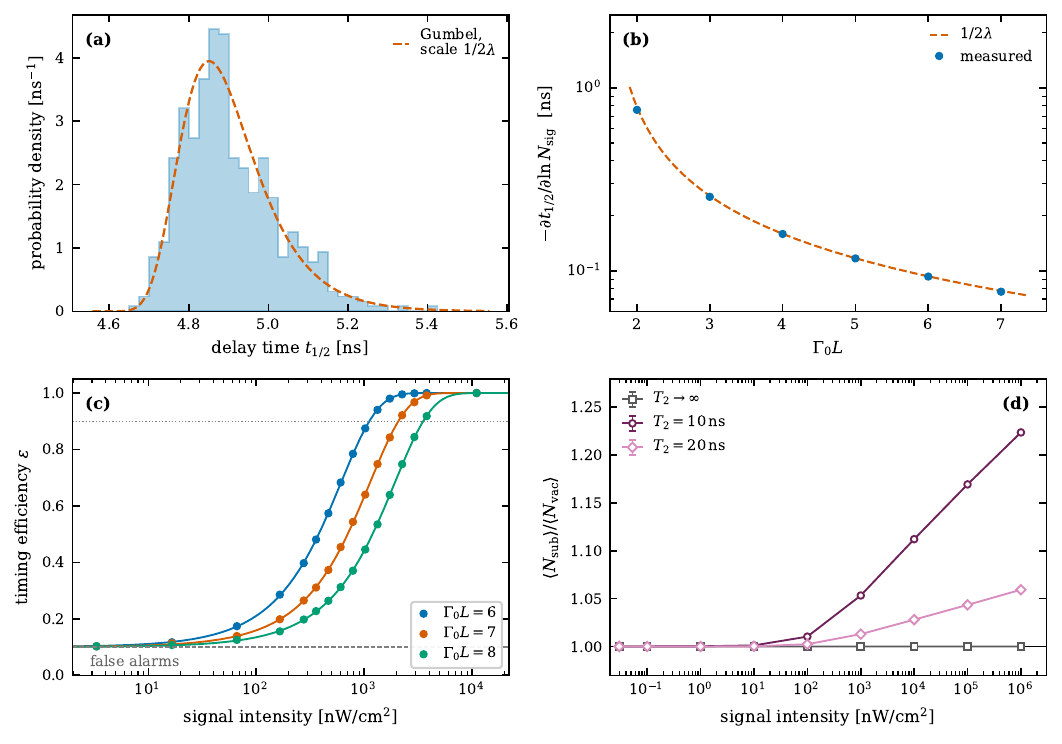}
\caption{\label{fig:burst}
    Dependence of the delay time on the vacuum and on a signal (top row), and response of the two readouts to a signal (bottom row), all at $L=30\,$cm. Panels (a) and (b) use $T_2\to\infty$, where the growth rate stays fixed, panel (c) uses $T_2=10\,$ns, and panel (d) compares $T_2=10$ and $20\,$ns with $T_2\to\infty$. (a)~Histogram of the delay times $t_{1/2}$ of $512$ shots with no signal (i.e.\ only vacuum) for $\GL=6$, in $25\,$ps bins, together with the Gumbel distribution of Sec.~\ref{sec:timing} (dashed). Its scale is fixed at $1/2\lambda$ and only its position is fitted, and the histogram is consistent with it. (b)~Shift of the delay time per unit $\ln N_{\rm sig}$ against $\GL$, with $N_{\rm sig}$ the number of signal photons. The points are measured, while the curve shows the prediction $1/2\lambda$. (c)~Timing efficiency $\varepsilon$ against signal intensity, at the three nonlinear rows of Table~\ref{tab:ops}. A shot counts as a detection when its pulse leaves before a cutoff time, set such that the vacuum alone passes in one shot out of ten---the false-alarm rate (dashed). The points come from sixteen independent ensembles of $512$ shots, and the signal intensity where they cross $\varepsilon=0.9$ (dotted) is the $I_{90}$ of Table~\ref{tab:ops}. The curves show Eq.~(\ref{eq:marcum}) with the vacuum seed fitted to each set of points, and move to the right at higher $\GL$ since the vacuum seed grows with density. (d)~Mean photon number $\langle N_{\rm sub}\rangle$ of the pulse at $\GL=6$, relative to its value with no signal, $\Nvac$. For $T_2\to\infty$ it stays at one, whereas at finite $T_2$ it rises, because an earlier pulse finds more of the coherence left. Each point comes from sixteen independent ensembles of $512$ shots, with a standard error smaller than the markers. The leftmost point is the pulse with no signal, drawn half a decade left of the weakest signal since a logarithmic axis has no zero.
    }
\end{figure*}

The photon number behaves differently, as Fig.~\ref{fig:burst}(d) shows. For $T_2\to\infty$ a pulse removes the same stored excitation no matter how it starts (Fig.~\ref{fig:response}(c)), so its photon number does not change with the signal. At finite $T_2$, on the other hand, an earlier pulse finds more of the coherence left and gives slightly more photons, so here the photon number goes up with the signal. The interesting part is that shots with the same delay time give nearly the same number of photons with or without a signal, so the signal acts on the pulse mainly through its delay time.

But why does the delay time change from shot to shot in the first place? Every pulse has to grow from a vacuum fluctuation, and a larger fluctuation needs less time to grow into a pulse. This is easiest to follow for $T_2\to\infty$, where the growth rate $\lambda$ stays fixed. Setting the growth $\lambda t$ equal to the growth needed in Eq.~(\ref{eq:criterion}), we find that the pulse saturates at the time $t=\frac{1}{2\lambda}\ln(N_{\rm sat}/N_{\rm seed})$. Above $\GL\approx2.4$ the light has the same shape in every shot ($M=1$, Sec.~\ref{sec:floor}), so the seed $N_{\rm seed}$ varies from shot to shot with an exponential distribution. Minus the logarithm of an exponential variable follows a Gumbel distribution, and therefore so does the delay time, with a scale $1/2\lambda$ and a standard deviation $\pi/\sqrt6$ times that. The same spread is familiar from superfluorescence~\cite{GrossHaroche,Haake79,VdW}, where it is likewise fixed in the early, linear stage of growth, even though the pulse itself is nonlinear~\cite{Polder,Haake80}.

A signal of $N_{\rm sig}$ photons adds to this seed, as a weak injected pulse does in superfluorescence~\cite{VS79,Carlson80}. If the signal is strong, the delay gets shorter by $1/2\lambda$ for every unit of $\ln N_{\rm sig}$, so the same $1/2\lambda$ that sets the spread also sets the shift. This is apparent in the simulations: at $\GL=6$ the delay times are consistent with a Gumbel distribution with scale $1/2\lambda$ (Fig.~\ref{fig:burst}(a)), and in this case the measured shift per unit $\ln N_{\rm sig}$ agrees closely with $1/2\lambda$ across density (Fig.~\ref{fig:burst}(b)). On the other hand, for $T_2=10\,$ns the gain decays while the pulse is still growing, and this makes the spread about two times wider for $\GL=6$ (Fig.~\ref{fig:response}(d) and (f)), as dephasing does in superfluorescence~\cite{Haake80}. We therefore take the timing limits in Table~\ref{tab:ops} from the full simulations at this $T_2$, which already include the wider spread, and not from the Gumbel formula.

The above analysis provides some guidance for how strong a detectable signal field will have to be. The cell response pulses will leave early when their seeds are large, so whether it will arrive soon enough to beat a cutoff time just depends on whether the seed plus the signal field is unusually large. The efficiency then only depends on the number of signal photons divided by the average vacuum seed, for which we give a closed form in Appendix~\ref{sec:stats}, and the $I_{90}$ criterion is met when this ratio is about five. The ratio does not depend on the cell, but the vacuum seed grows with density, and this is why the timing limits in Table~\ref{tab:ops} go up with $\GL$. If we fit the seed to each measured curve, the closed form goes through every point of Fig.~\ref{fig:burst}(c) within the statistical error of the points. We nevertheless read the limits of Table~\ref{tab:ops} off the measured curves themselves.

The limits keep going up beyond the densities of Table~\ref{tab:ops}. To see how far, we have also run the timing analysis at the densities proposed in Refs.~\cite{Fukumi,BBS}, $\GL\approx13.5$--$270$, keeping $T_2=10\,$ns. Above $\GL\approx10$ the cell can emit more than one pulse in a shot, so here we time the first one. The limit grows nearly in proportion to the density, from about $10^4\nwcm$ at the lowest to nearly $2\times10^5\nwcm$ at the highest.

Let us now compare timing with photon counting. So far we have assumed that the cell is prepared the same way in every shot. Then, at $T_2=10$ and $20\,$ns, the two readouts detect a signal equally often (first row of Table~\ref{tab:prep}). Both depend only on how many photons start the pulse, from the vacuum and the signal together. The more photons start it, the earlier the pulse leaves and the more photons it carries, so the two readouts pick out the same shots.

\begin{table}[t]
\caption{\label{tab:prep}Percentage of shots in which a signal of $10^3\nwcm$ is detected at $\GL=6$, for a Gaussian shot-to-shot spread in $2n\rho_{eg}$. ``Both'' combines the two readouts as described in the text, with the weights set on a quarter of the $2048$ shots and tested on the rest. Standard errors are at most two percentage points.}
\begin{ruledtabular}
\scriptsize
\begin{tabular}{lcccccc}
 & \multicolumn{3}{c}{$T_2=10\,$ns} & \multicolumn{3}{c}{$T_2=20\,$ns} \\
Spread & Timing & Counting & Both & Timing & Counting & Both \\
\hline
$0\%$ & 86 & 86 & 85 & 83 & 83 & 82 \\
$1\%$ & 72 & 53 & 85 & 74 & 32 & 83 \\
$2\%$ & 52 & 31 & 85 & 56 & 20 & 83 \\
$5\%$ & 26 & 18 & 63 & 29 & 13 & 77 \\
\end{tabular}
\end{ruledtabular}
\end{table}

In an experiment, however, the preparation will change somewhat from shot to shot, and then the two readouts are no longer the same. A shot prepared at a slightly higher coherent density saturates earlier and stores more excitation, so it looks like a signal in both readouts, but more so in photon counting. Table~\ref{tab:prep} shows this for the weaker signal of Fig.~\ref{fig:response}(a), with both cutoffs reset at each spread to keep the false-alarm rate at one in ten. If $2n\rho_{eg}$ varies by one percent, timing still detects it in about seven shots out of ten, while photon counting detects it in only about half, and this gap gets bigger with $T_2$. This means we should record both readouts, since the delay time carries the signal and the photon number tells us how strongly each shot was prepared. A linear combination of the delay time and the logarithm of the photon number, with weights calibrated once on a known signal, then gives back the efficiency of an identically prepared cell for variations of up to about two percent. Near threshold, the same one percent hardly changes the counting limit.

\section{Conclusions}
\label{sec:summary}

In this work, we looked at how to tell a weak signal apart from the amplified vacuum in a parahydrogen cell prepared with a macroscopic two-photon coherence. Such a cell amplifies the vacuum along with the signal, so it can give off light even when there is no signal at all. Using $1{+}1$-dimensional Maxwell--Bloch simulations, we compared two ways to read it out, counting the photons and timing the superradiant pulse. For simplicity, we took a uniformly prepared $30\,$cm cell with one transverse mode and $T_2=10\,$ns, and a signal that enters at one face when the cell is prepared. Each limit is the signal that is detected in nine shots out of ten, with false alarms in one shot out of ten.

We find that the optimal readout method to use depends on how strongly the cell amplifies the vacuum. While the cell response is linear, simple photon counting appears to be the advantageous readout method. It works best near threshold, where it detects signals of a few nanowatts per square centimeter. The response saturates once the vacuum alone can grow into a pulse before the gain fades with the coherence, and a simple growth criterion predicts where this happens. Once the cell response saturates, timing is the readout to use, and the photon number is still useful as a check on how the shot was prepared. A signal then makes the pulse leave earlier, and timing detects signals of order a microwatt per square centimeter just above the onset of saturation.

Interestingly, above threshold a denser cell needs a stronger signal, even though it has more gain. This is because the vacuum is already inside the cell when the growth starts, while a signal first has to enter through a face. In the nonlinear regime, the vacuum seed that the signal has to beat also grows with density. At the densities proposed in Refs.~\cite{Fukumi,BBS} our cell lies well above the onset of saturation if $T_2$ stays at $10\,$ns there (Fig.~\ref{fig:map}). Timing then detects signals of about $10\,\mu\mathrm{W/cm^2}$ at the lowest of these densities and nearly $200\,\mu\mathrm{W/cm^2}$ at the highest. In practice, the preparation will vary from shot to shot. A shot prepared at a higher coherent density mimics a signal, more in its photon number than in its delay time, so timing is affected less. It is therefore useful to record both. A combination of the two readouts recovers the efficiency of an identically prepared cell for variations of up to about two percent.

Our work can be made more realistic in several ways, most notably when it comes to modeling different signal inputs. For the dark photon of Ref.~\cite{BBS}, we have checked that the cell responds to it as it does to a signal entering at a face, as assumed in this work, so our readout methods and modeling apply to it directly. Neutrino pair emission and axions will need a separate treatment. The coherence time can also be modeled more completely. Here we kept $T_2$ fixed to a few values, but in a gas we expect collisions to shorten it as the density goes up~\cite{BischelDyer}, which would move the onset of saturation to higher $\GL$, possibly beyond the lowest of the proposed densities. Finally, a real cell is going to be substantially wider than one transverse mode. Its coherence builds up over the duration of the pump, and it changes across and along the cell as the pump is absorbed~\cite{Vaquero17}.

The main message of this paper is that the gain that makes such a parahydrogen cell attractive as a detector also amplifies the vacuum, and that this sets both the weakest signal the cell can detect and how the cell should be read out. An experiment with a particular coherent density, cell length and coherence time can find its regime in Fig.~\ref{fig:plane}, and with it, a corresponding optimal readout method, which can be further refined in future work.

\begin{acknowledgments}
We thank Joerg Jaeckel and Ningqiang Song for discussions. This work was supported by NSERC, and by the Arthur B. McDonald Canadian Astroparticle Physics Research Institute. In preparing this paper, we used Claude Opus 5.5 by Anthropic to help with literature searches, textual revisions, debugging simulation and plotting code, and to check the manuscript for errors and inconsistencies.
\end{acknowledgments}

\bibliographystyle{apsrev4-2}
\bibliography{references}

\appendix

\section{Conventions and couplings}
\label{sec:conv}

All our units are rationalized (Heaviside--Lorentz) units. The polarizabilities in Table~\ref{tab:conv} come out $4\pi$ times the Gaussian values in Tables III and IV of Ref.~\cite{KolosWolniewicz}---the same factor of $4\pi$ that Ref.~\cite{YoshimuraSasao14} uses (whose convention we follow, although their $\alpha_{eg}$ is half of ours). Our $\alpha_{eg}$ is the $v=0$ to $v=1$ matrix element of the polarizability averaged over orientations, with both time orderings added up. We checked these numbers on the diagonal term: $\alpha_{gg}$ reproduces the measured refractive index of H$_2$ to within a percent~\cite{KolosWolniewicz}.

The value of $\alpha_{eg}$ is not the same across earlier papers, and we believe this stems from unit conversion errors and undercounting the number of time orderings in the two-photon process. Reference~\cite{KolosWolniewicz} gives $0.110\times10^{-24}\,\mathrm{cm^3}$ in Gaussian units, and in properly applied Heaviside--Lorentz units we get $4\pi$ times that. Reference~\cite{Fukumi} quotes a value half as large as the Gaussian one, $0.055\times10^{-24}\,\mathrm{cm^3}$, while Ref.~\cite{BBS} quotes a value half as large as that, $0.0275\times10^{-24}\,\mathrm{cm^3}$.

\section{Numerical method}
\label{sec:method}

\paragraph{State variables and integration.}
Every shot starts with the cell freshly prepared at $t=0$ and runs until the light is gone, and we record the flux through one face. At every grid point we keep the two field envelopes of Eq.~(\ref{eq:field}) plus the two-photon Bloch vector. Its first two components hold the coherence between $v=0$ and $v=1$, and the third one holds the population difference. At $t=0$ it points along the first component everywhere in the cell. We step the fields and the Bloch vector forward together and drop none of the nonlinear terms. The time step equals the grid spacing, so in one step light moves exactly one grid point, and at each point a Runge--Kutta step handles the coupling between light and molecules.

\paragraph{Vacuum input and matched subtraction.}
For the vacuum---half a photon in every mode---we use a random classical field, Gaussian and band-limited~\cite{Polder,Bai}. This field is already in the cell at $t=0$, and more of it keeps coming in through both open ends. While the dynamics stay linear, averaging the intensity classically gives the same answer as the quantum average. That is why the average photon numbers come out right everywhere in the linear regimes. It also holds for how each pulse gets seeded, because the delay time is mostly fixed while the field is still small.

Part of the outgoing intensity is the zero-point field itself, which the cell does not make. To get rid of it, each run gets a partner run with the same random numbers but with $\Omega_{eg}=0$, in which no photons are created. The difference between the two, $N_{\rm sub}$, is then the photon number the cell produced ($N_{\rm vac}$ for a shot with no signal). The variance of $N_{\rm vac}$ ends up too small by exactly $\tfrac12\Nvac$~\cite{Bai}. Take a single mode with average $\Nvac$: quantum mechanics gives a variance $\Nvac(\Nvac+1)$, the classical field only $\Nvac(\Nvac+\tfrac12)$. We add this difference back by hand, as the term $\tfrac12\Nvac$ in Eq.~(\ref{eq:emin}).

\paragraph{Numerical settings.}
At finite $T_2$ a run goes on until the gain has died away and the light is out of the cell---running for twice as long does not change $\Nvac$. The grid has $48$ to $160$ points across the cell, and the vacuum is cut off at a quarter of the grid's Nyquist frequency.\footnote{That band edge sits well above the gain bandwidth, and once it is past a few $\Gamma_0$ the amplified vacuum hardly changes.} If we refine the grid, $\Nvac$ and $\Gamp$ move together. So $I_{\rm eq}$, which depends on their ratio, stays inside the ensemble scatter below threshold and across the linear unstable regime, up to the onset of saturation. One last detail: the pulse traces in Fig.~\ref{fig:response} are smoothed over a few grid steps to take out a grid-scale oscillation, and no photon number changes because of this.

\paragraph{Shots that emit a pulse.}
We also checked the test of Sec.~\ref{sec:dark} against a second one that looks at energy instead of time. A pulse leaving at time $t$ can take out no more than the excitation that is still coherent, which is a fraction $e^{-t/T_2}$ of what is stored in its mode volume. So in the second test a shot emits a pulse if it takes out more than half of this coherent excitation. Both tests put the onset in the same place, to within $0.02$ in $\GL$, for both values of $T_2$. At $\GL=6$ and $T_2=10\,$ns a pulse leaves after roughly $0.6\,T_2$ and takes about half of the stored excitation with it.

\section{Detection statistics}
\label{sec:stats}

\paragraph{Pulse timing.}
We saw in Sec.~\ref{sec:timing} that in the nonlinear regime a pulse is seeded by a single mode whose amplitude is Gaussian. We call a pulse a detection if it shows up before a cutoff time. The cutoff is picked so that the vacuum alone beats it in one shot out of ten---the false-alarm rate of $I_{90}$. The efficiency is then just the chance that seed and signal together beat the cutoff,
\begin{equation}
\varepsilon=\int_{\ln10}^{\infty}e^{-(y+r)}\,I_0\!\left(2\sqrt{ry}\right)dy .
\label{eq:marcum}
\end{equation}
In this formula $r=N_{\rm sig}/\langle N_{\rm seed}\rangle$ is the number of signal photons over the average vacuum seed $\langle N_{\rm seed}\rangle$, with both counted over the same time. Here we define $y$ as the photon number of both the seed and signal fields together, given in terms of $\langle N_{\rm seed}\rangle$, and $I_0$ is the modified Bessel function. This is essentially an integral over Gaussian noise with a fixed signal~\cite{Rice}, which is the well-known Marcum function for radar detection~\cite{Marcum}.

\paragraph{Photon counting.}
For the criterion $I_{90}$ of Sec.~\ref{sec:floor} we need the statistics of signal plus background. Since the amplified vacuum is a sum of independent thermal parts, we model the background photon number with a gamma distribution that has the mean and the full variance of Eq.~(\ref{eq:emin})~\cite{Goodman}. The shape parameter of this distribution is $(I_{\rm eq}/I_{\rm min})^2$, and it tends to $M$ as the photon number grows. Early in the linear unstable regime $M$ drops to one, and the background becomes exponential (Table~\ref{tab:ops}). A coherent signal adds a fixed amplitude to these same parts. Signal plus background then follows the signal-plus-noise distribution under the integral of Eq.~(\ref{eq:marcum}), generalized to that many parts, and this is what we compute the counting $I_{90}$ from.

\end{document}